# Angle-dependent magnetoresistance and size effects in ultraclean $CaVO_3$ thin films

**Tilman Kotowenko[1], Mahni Müller[1], Olivio Chiatti[1], Tatiana Kuznetsova[2], Roman Engel-Herbert[2,3] and Saskia F. Fischer[1,4]**

[1] Novel Materials Group, Institute of Physics, Humboldt-Universität zu Berlin, Newtonstr. 15, 12489 Berlin, Germany

[2] Department of Materials Science and Engineering, The Pennsylvania State University, University Park, PA 16802 USA

[3] Paul Drude Institute for Solid State Electronics, Hausvogteiplatz 5-7, 10117 Berlin, Germany.

[4] Center for the Science of Materials Berlin, Humboldt-Universität zu Berlin, Zum Großen Windkanal 2, 12489 Berlin, Germany

| | | |
| --- | --- | --- |
| Corresponding authors: | Olivio Chiatti | chiatti@physik.hu-berlin.de |
| | Saskia F. Fischer | sfischer@physik.hu-berlin.de |
| | Roman Engel-Herbert | engel-herbert@pdi-berlin.de |

Ultraclean epitaxial thin films of $CaVO_3$, a transparent transition metal oxide, are of interest due to their strong electronic correlations. Multi-band transport governs the temperature-dependent resistivity with Fermi liquid behaviour. However, phenomena of the magnetoresistance (MR), such as anisotropies and a linear high-field component, remain unresolved. Here, we investigate the angular dependence of the MR up to 7 T at 5 K and 55 K, in van-der-Pauw and four-probe geometry, which show consistently linear MR. A dominant two-fold symmetry in the angle-dependent MR suggests a significant influence of thin film effects. Maximum values at 7 T (5 K) are about 58% for perpendicular, 48% for transversal and 22% for longitudinal MR, respectively, which are strongly enhanced compared to bulk. A fine-structure in the angle-dependent MR shows features of the order of a few percent at 5 K with four- and two-fold symmetries. These are accounted for by Fermi surface properties and surface scattering, respectively.

# I. INTRODUCTION

Correlated metals like calcium vanadate ($CaVO_3$) or strontium vanadate ($SrVO_3$) are conducting oxides and interesting candidates for transparent electronic applications, such as electrodes for photovoltaic or display technologies[1-3]. Both vanadates crystallize in a perovskite structure, cubic for $SrVO_3$ and cubic with orthorhombic distortions for $CaVO_3$, which results in a stronger electron correlation[4]. A non-linear Hall effect for ultraclean epitaxial thin films of both oxides results from multi-carrier charge transport, with electron and hole channels of different mobility[5-6]. For the cubic perovskite structure ($SrVO_3$) a three-fold Fermi surface has been found by DFT calculations[5], consisting of an open ‘jungle-gym’ shaped outer surface and two cubic inner surfaces, with the middle one having rather sharp edges and the innermost one being slightly more rounded. For the orthorhombically-distorted Fermi surface ($CaVO_3$) such calculations are more difficult[7] and remain to be confirmed.

Various magnetoresistance (MR) phenomena are reported for stoichiometric $CaVO_3$ single crystals with high purity: unsaturated magnetoresistance ranging from approximately quadratic[8] to approximately linear[9] depending on magnetic field and temperature, and an anisotropy of the magnetoresistance along the different crystallographic axes[9].

While the non-saturating high-field (linear) magnetoresistance may originate intrinsically from open orbits in the multi-band structure[10] or impeded orbital motion[11], it may also originate from extrinsic mesoscopic electronic inhomogeneities[12,13]. In this study, we employ angle-dependent magnetoresistance measurements in order to reveal anisotropies of intrinsic and extrinsic nature.

Here, we investigate the angular dependence of magnetotransport properties of ultraclean epitaxial $CaVO_3$ thin films at 5 K and 55 K for magnetic fields up to 7 T. We observe both classical and Fermi surface effects in the MR, and confirm enhanced values with respect to bulk[6] for perpendicular fields, which extend to all angles. Furthermore, the linear MR for perpendicular field[6,9] is confirmed and also observed for all angles. Thin-film and surface effects are considered by discussing angle-dependent surface scattering. The temperature- and field-dependence of the magneto- and Hall-resistance demonstrate the complex electronic structure of $CaVO_3$.

## II. RESULTS

The metallic-like temperature-dependent sheet resistance of $CaVO_3$ thin film measured in van-der-Pauw geometry is shown in Fig. 1b: After the film growth (filled symbols) the residual-resistance ratio is $RRR = \frac{R_s(300\,K)}{R_s(4\,K)} = 98$. Aging effects after three years lead to a slight increase in the sheet resistance (open symbols) and a decrease of the $RRR = 72$. The temperature dependence of the resistance can be approximated by a power law behaviour as $R_s = R_{s,0} + C \cdot T^{\alpha}$, where exponent $\alpha$ depends on the scattering mechanisms at the relevant temperature regime, and $C$ is a constant. Deviations from the Bloch-Grüneisen model ($\alpha = 5$ for $T < \theta_D$ and $\alpha = 1$ for $T > \theta_D$, where $\theta_D$ denotes the Debye-temperature[14]) are well-known[6,9,15-18] for the strongly correlated metal $CaVO_3$ and reflect the dominant scattering mechanisms in different temperature regimes. The inset in Fig. 1b shows that the exponent $\alpha$ increases from 2 at room temperature to a maximum of 3 at about 40 K. For lower temperatures it approaches about 2 down to 4.2 K. The high electron-electron scattering in correlated metals like $CaVO_3$ can be approximated in the Fermi-liquid model and gives rise[14] to $\alpha = 2$. These observations are agree with those[5,19] in ultraclean films of the correlated metal $SrVO_3$. Calculations made for $SrVO_3$ attribute this behaviour to an increasing contribution of higher-energy optical phonons with strong electron-phonon coupling for increasing temperatures[20]. It was also shown that a fit using a polaronic transport model could describe the temperature dependence well[19].

In Fig. 1c the *perpendicular* magnetoresistance is shown. While the magnetoresistance is almost linear at 5 K, it is predominantly quadratic at 55 K (see also the Supplementary Material, Fig. S2). For both temperatures, no saturation is observed up to 7 T in agreement with previous findings[6,9,15]. Figure 1d depicts accordingly the Hall-resistance $R_H$. At 5 K, a non-linearity at low fields is indicative of multi-band transport with predominantly two electron-like charge carriers[6]. By fitting the Hall-coefficients in a two-band model, as a first approximation for the main charge carriers, the charge carrier densities $n$ and mobilities $\mu$ are obtained (for details see Supplementary Material S3). At 5 K a first electron-like carrier with $n_1^{5K} \approx 7.8 \cdot 10^{21}\ \mathrm{cm}^{-3}$ and $\mu_1^{5K} \approx 1104\ \frac{\mathrm{cm}^2}{\mathrm{Vs}}$ is determined and a second electron-like carrier with $n_2^{5K} \approx 1.64 \cdot 10^{20}\ \mathrm{cm}^{-3}$ and $\mu_2^{5K} \approx 5710\ \frac{\mathrm{cm}^2}{\mathrm{Vs}}$. At 55 K the values for the charge carrier densities are increased and for the mobilities decreased as expected: the first electron-like carrier density increases to $n_1^{55K} \approx 9.78 \cdot 10^{21}\ \mathrm{cm}^{-3}$ and the mobility decreases to $\mu_1^{55K} \approx 443.5\ \frac{\mathrm{cm}^2}{\mathrm{Vs}}$. At 55 K, the second carrier channel exhibits a hole-like behaviour with $n_2^{55K} \approx 8.3 \cdot 10^{18}\ \mathrm{cm}^{-3}$ and a mobility of $\mu_2^{55K} \approx 2660\ \frac{\mathrm{cm}^2}{\mathrm{Vs}}$. The sign change of $n_2$ with increasing temperature is discussed in the Supplementary Material S3. At 5 K for 7 T the first carrier reaches $\mu \cdot B \approx 0.77$, while the second carrier reaches $\mu \cdot B \approx 4$.

The angle-dependent magnetoresistance (MR), measured in van-der-Pauw geometry, is depicted in Figs. 2a and b. Generally, the MR is well represented by $MR \propto |\cos\theta|$, leading to a two-fold symmetry (see also Supplementary Material, Fig. S5). This reflects the effective perpendicular field component, which leads to a MR contribution by classical Lorentz-force localization. This behaviour is observed for both temperatures. However, at 5 K a further fine-structure is visible, e.g. small extrema near $\theta = 0°/180°$ (perpendicular MR) and deviations near 45°. These disappear at 55 K, suggesting thermal broadening of the Fermi-Dirac distribution function.

The field dependence of the *perpendicular* and *in-plane* MR is shown in Figs. 2c and d. At 5 K (Fig. 2c) a dominant linear contribution and at 55 K (Fig. 2d) an additional $B^2$-dependence occurs (see also Fig. S2). The latter indicates classical behaviour.

In order to analyse the *in-plane* angular dependence of the MR, a longitudinally aligned four-probe geometry is employed to distinguish between *transversal* and *longitudinal* MR. These measurements were performed on a $CaVO_3$ thin film with a lower $RRR = 60$. In Fig. 3a the two different configurations for rotation of the magnetic field from perpendicular to in-plane are sketched. For $\theta_{\perp}$ the plane of rotation of the magnetic field is transversal to the applied current, with $\theta_{\perp} = 0°$ yielding perpendicular and $\theta_{\perp} = 90°$ yielding transverse magneto-resistance. For $\theta_{\parallel}$ the field goes from perpendicular to parallel to the current, resulting in longitudinal magnetoresistance for $\theta_{\parallel} = 90°$. In Fig. 3b perpendicular, transversal and longitudinal MR are shown as a percentage $MR := (\frac{R(B)}{R(0\,T)} - 1) \cdot 100\%$ at a temperature of 4.5 K. The linear perpendicular MR ($\theta = 0°$) confirms that observed for the film with $RRR = 72$ (see Figs. 1c and 2c). The slope of the transversal and longitudinal MR decreases with increasing magnetic field, which may indicate that the influence of surface scattering reduces the linear contribution. For magnetic fields $B < 3\ \mathrm{T}$ the transversal MR is of the same order as the perpendicular MR (Fig. 3b), with a fine-structure near $\theta = 0°$ and $180°$ (see also Fig. 3d, described below). This hints towards specular scattering of the charge carriers at the surfaces.

At higher fields, skipping orbits at the surfaces may lead to a reduction of the transversal MR. The longitudinal MR, instead, is reduced by a half, but still yields 22 % at 7 T. This may be attributed to the finite width over which the charge current spreads, creating current components perpendicular to the magnetic field.

The transition from perpendicular to transversal MR is shown in Fig. 3d, and from perpendicular to longitudinal MR in Fig. 3f. For both configurations, the two-fold symmetry is confirmed, as observed in the film with $RRR = 60$ (Fig. 2). The two-fold symmetry shows prominent minima for all in-plane magnetic fields at $\theta = 90°/270°$. Similarly, a four-fold symmetry with fine-structure at $\theta_{\perp,\parallel} = 45°, 135°, 225°, 315°$ is confirmed for fields $B \geq 3\,T$. Additionally, in the transversal MR, the small minima at $\theta_{\perp} = 0°/180°$ up to 4 T, become small maxima at higher fields (Fig. 3d). The two-fold symmetry is clearly depicted by the polar plots of Figs. 3c and e. The four-fold symmetry in the transversal MR in the intermediate field range (up to 4 T) becomes apparent in Fig. 3c.

In Fig. 4, we demonstrate the equivalence of the MR measurements using the van-der-Pauw and the so-called four-probe geometry. To compare both methods, the average of measurements over both current directions are shown, where the van-der-Pauw formula and an arithmetic average were applied, respectively. The overall and detailed features of the MR characteristics taken at equal fields are remarkably similar. The offset in MR taken from the two films results from their slightly different RRR (72 and 60), which yields a slight difference in their mobilities. This is confirmed by the equal ratio of their MR and mobility values: $\frac{MR(RRR=60)}{MR(RRR=72)} \approx 0.88 \approx \frac{\mu(RRR=60)}{\mu(RRR=72)}$. For van-der-Pauw measurements there exist no distinct transversal and longitudinal MR measurements. The similarity of the averaged MR between the two methods demonstrates the in-plane isotropy and film homogeneity.

# III. DISCUSSION

In general, the measured perpendicular magnetoresistance compares well with previous studies[6,9,15]. A positive magnetoresistance is indicative for stoichiometric $CaVO_3$ with magnetic-field induced carrier localization. In thin films, finite size effects and substrate-induced tensile strain (0.47%) may be the origin for an enhanced magnetoresistance[6] (32% at 5 T, 4 K) as compared to single crystals[9] (2% at 5 T, 2 K).

In the following we discuss the (linear) non-saturating MR (Fig. 2c and 3b). Recently, for a dominating linear magnetoresistance in epitaxial $CaVO_3$ thin films various extrinsic and intrinsic mechanisms have been discussed[6].

An extrinsic mechanism for the linear MR may occur in thin epitaxial films with macroscopic lateral dimensions, if mesoscopic spatial inhomogeneity in charge carrier density or mobility plays a role[12,13] (Parish-Littlewood model). For the ultraclean epitaxial thin films under investigation, the measurement results yield an $MR \propto |\cos\theta|$ with the same fine-structure from all contact geometries, despite slightly different *RRR* (Fig. 4). In the presence of inhomogeneities the averaged MR would depend sensitively on the averaging directions. Therefore, we exclude mesoscopic inhomogeneities of charge carrier density and mobility in a significant amount.

Several intrinsic mechanisms in $CaVO_3$ should be considered: open orbits on the Fermi surface[10,21] and anisotropy of scattering (mobility) on behalf of the bandstructure[12]. Open orbits along specific directions in *k*-space may result in strong anisotropy in the angle-dependent MR (see e. g. in metallic systems[10,14]) and lead to non-saturating MR. However, while in our epitaxial $CaVO_3$ thin films the anisotropy in the MR is clearly visible (see polar plots in Fig. 3c and e), it is much less pronounced than for typical metals[10,12], in which open orbits are the dominant source for the linear magnetoresistance. Regarding intrinsic anisotropies due to the mobilities of multi-band charge carriers in the $CaVO_3$ films, in this study no experimental distinctions can be made.

Instead, we consider another intrinsic mechanism: the model of impeded orbital motion[11], where periodically on the Fermi surface local impedance to the cyclotron motion can arise, e.g. by a reduction in scattering time or by an enhancement of the effective mass. Both mechanisms may play a role for the three anisotropic Fermi surface sheets of $CaVO_3$. Using the Boltzmann transport equations and disregarding thermal broadening of the Fermi distribution and any other anisotropies, this model leads to linear and unsaturated magnetoresistance for fields higher than $B^* = \frac{W}{\mu}$, where $W$ denotes the sector size in radians between the local impedance regions in $k$-space. For $CaVO_3$ this is relevant because for two of the three Fermi surface sheets, the outer jungle-gym and the middle cubic sheet[22], sharp corners occur, while the inner sheet is slightly more rounded and cubic. Sharp corners of the Fermi surface in $k$-space can lead to enhanced scattering, impeding the motion of charge carriers in the crystal. Because of the pseudo-cubic symmetry, $W = \frac{\pi}{2}$ and $B^* = \frac{\pi}{2\mu}$. Here, for our films at 5 K, this results in $B^*$-field values of approximately 14.2 T and 2.75 T for the first and second charge carriers, respectively. In our experiments of up to 7 T the second charge carrier should play the dominant role for a linear MR. A decrease of the high-field MR at 55 K is in accordance with this model, as the mobility decreases with increasing temperature.

In the following, we discuss the contributions to the linear MR of the two main charge carriers, in a first approximation. The cyclotron orbits of radius $r_c(B) = \frac{\hbar k_F}{|q|B}$, where $k_F = (3\pi^2 n)^{\frac{1}{3}}$, lie in a plane perpendicular to the applied magnetic field $B(\theta)$, where $\theta$ is the angle to the film normal. On one hand we compare $r_c$ to the *effective* mean free paths of the charge carriers $l_f = \frac{\hbar}{|q|} k_F \mu$, and on the other hand to the film thickness $d$. At 5 K, using the charge carrier densities from the two-band fits, we determine the minimum values $r_{c,1}(7\,T) \approx 576 \text{ nm}$ for the first charge carrier and $r_{c,2}(7\,T) \approx 159\ \mathrm{nm}$ for the second charge carrier, respectively. For all magnetic fields $r_c(B)$ exceeds the film thickness $d \approx 38\ \mathrm{nm}$.

While the mean free path $l_{f,1} \approx 445\ \mathrm{nm}$ for the first charge carrier is smaller than $r_{c,1}(B)$ at all magnetic fields up to 7 T, the mean free path $l_{f,2} \approx 636\ \mathrm{nm}$ of the second charge carrier is smaller than $r_{c,2}(B)$ for $B \leq 2\ \mathrm{T}$. Therefore, the first charge carrier is in a low-field limit ($\mu B < 1$) at all fields, but the second charge carrier crosses into the high-field limit ($\mu B > 1$) at $B \approx 2\,T$. In the low-field limit the effect of impeded orbital motion in the MR is masked, due to considerable amount of scattering along the orbit in $k$-space. Whereas in the high-field limit, the orbital motion of an electron in $k$-space is impeded primarily by periodic regions on a four-fold symmetric Fermi surface[11]. Therefore, we consider the second charge carrier as dominant for the linear MR at 5 K. However, at 55 K both charge carriers are in their low-field limits and the MR shows a superposition of the expected $B^2$-dependence and a linear term (see Supplementary Material S2). In conclusion, we attribute the intrinsic mechanism of impeded orbital motion and to a lesser extent the occurrence of open orbits as the main contributions to the (linear) non-saturating MR.

For stoichiometric bulk $CaVO_3$ single crystals ($RRR \approx 24$) only limited angle-dependent magnetoresistance data are available[9], which show an anisotropic positive MR, consistent with the results of magnetization measurements. However, the reported MR at 7 T and 2 K is approximately only 4% in the bulk. The observed maximum MR of approximately 60% in our epitaxial $CaVO_3$ films ($RRR = 72$) is therefore strongly enhanced. This may find its origin in the higher purity of the epitaxial films (the surface-limited $RRR$ yields only a lower boundary), in the tensile strain[6,23] of 0.47%, and in finite size effects due to the film thickness[23] of $d \approx 38\ \mathrm{nm}$.

As given in the section Results, we find an overall behaviour of $MR \propto |\cos\theta|$, leading to a two-fold symmetry with a maximum MR for perpendicular fields ($\theta = 0°$) and a minimum MR for in-plane fields ($\theta = 90°$), in accordance with a dominating MR contribution by classical Lorentz-force localization in thin films. Size effects on the angular dependence of the MR play a role, since for both charge carriers $l_f \gg d$ and the effect of scattering at the film surfaces may not be neglected compared to the bulk magnetotransport. Here, we define the projection to the film normal of the cyclotron radius as $\tilde{r}_c(\theta) = r_c \cdot |\sin\theta|$, which is a measure for the influence of classical size effects in the magnetotransport of thin films[24]. At 5 K, the projected diameter $2\tilde{r}_c$ exceeds the film thickness at angles $|\theta| > 2°$ and $|\theta| > 7°$ for the first and second charge carriers, respectively (see Supplementary Material Fig. S4). Note, the classical Lorentz-induced MR also explains that the MR in transversal in-plane field ($\theta_{\perp} = 90°$) is larger than that in longitudinal in-plane field ($\theta_{\parallel} = 90°$), up to a factor 2 at 7 T (Fig. 3d and f).

In the following, we discuss the fine-structure evident in Figs. 3d, f and 4. The four-fold symmetry of the fine-structure at multiples of $\theta_{\perp} = 45°$, seen in Fig. 3d at high fields and 4.5 K, suggests effects related to the four-fold symmetric Fermi surface of $CaVO_3$. This is supported by the fact that at 55 K these effects are washed out by thermal broadening.

However, the two-fold symmetry of the shoulder-like fine-structure near $\theta = 0°$ and $180°$, see Fig. 4, may also have a geometric origin from an angle-dependent specularity parameter for scattering at the surfaces. In a first approximation, the application of the Soffer-Cottey model[25,26] (for details, see Supplementary Material S6) yields a specularity parameter $p$. A value of $p = 1$ denotes the case of fully specular scattering at the surface and $p = 0$ fully diffusive scattering, which depends on the surface roughness and the Fermi wavelength of the charge carriers. The shoulder-like fine-structure near perpendicular fields in Fig. 4 may stem from a variation in $p$. In Fig. 5, we show the specularity parameter $p(\theta)$ for a range of the ratio of surface roughness to Fermi wavelength $\Delta d_{RMS}/\lambda_F$. For perpendicular fields ($\theta = 0°$ and $180°$) specular surface scattering is obtained, $p \approx 1$, independent of surface roughness. However, its decrease with increasing angle can result in a slight increase in MR. In the extreme case of in-plane fields ($\theta = 90°$) the diffusive scattering can increase up to $p \approx 0$, for increasing ratio $\Delta d_{RMS}/\lambda_F$. In our films[23], $\Delta d_{RMS} \approx 0.13$ nm and for the first and second charge carriers $\lambda_F \approx 1.0$ nm and $3.7$ nm, respectively. The corresponding ratios of $\frac{\Delta d_{RMS}}{\lambda_F} \approx 0.13$ and $0.035$ are depicted by thicker lines in Fig. 5.

The field-dependent emergence of a small cusp at $\theta = 0°$ and $180°$, instead, may be attributed to the field-dependence of the effective mean free path[24]: $l_{\text{eff}}^{-1}(B) = l_f^{-1} + r_c^{-1}(B)$. The effective mean free paths decrease for the first charge carrier from $l_{\text{eff},1}(1\text{ T}) \approx 445\text{ nm} \approx l_{f,1}$ to $l_{\text{eff},1}(7\text{ T}) \approx 350\text{ nm}$, and for the second charge carrier $l_{\text{eff},2}(1\text{ T}) \approx 550\text{ nm} < l_{f,2}$ and $l_{\text{eff},2}(7\text{ T}) \approx 150\text{ nm}$. A magnetoresistance increase based on the field-dependent $l_{\text{eff}}$ is particularly effective for exact perpendicular fields, where the effects of surface scattering are minimal.

# IV. CONCLUSION

The maximum magnetoresistance of about 60% in ultraclean epitaxial $CaVO_3$ thin films is strongly enhanced compared to bulk, which may originate from a higher purity, a tensile strain of 0.47%, and finite size effects. From the angle-dependent magnetotransport measurements in different geometries, intrinsic mechanisms are considered to be the main contributions to the high-field linear magnetoresistance, in particular impeded orbital motion and to a much lesser extent open orbits in $k$-space. From the multiband analysis, two electron-like charge carriers are identified, of which the carrier with higher mobility $\mu_2 \approx 5710\text{ cm}^2/\text{Vs}$ (5 K), is attributed to be dominant in the linear MR. While the major angle-dependent variation in the MR of up to 25% with a two-fold symmetry can be explained by classical thin film size effects, the four- and two-fold-symmetric fine-structure may originate from the Fermi surface symmetry, angle-dependent surface scattering and field-dependent variation of the effective mean free path. This calls for detailed experimental and theoretical investigations of size and strain effects and of the MR in comparable ultraclean correlated metal films of undistorted perovskite structure (e.g. $SrVO_3$). Our findings demonstrate that enhanced purity and the influence of size effects, for a correlated metal with multiple carriers stemming from a non-spherical nested Fermi surface, can induce strongly enhanced magnetoresistance. These fundamental insights may be relevant to the development and size control of ultra-thin correlated metal films for electronic applications.

## Author’s contributions

T. K., M. M., O. C., and S. F. F. conceived and planned the experiments. T. Ku. and R. E.-H. performed the film growth. T. K. and M. M. performed the transport experiments. All authors interpreted the data. T. K., O. C., R. E.-H., and S. F. F. wrote the manuscript with the input from all authors.

## Acknowledgements

M. M., R. E.-H. and S. F. F. acknowledge the support from the Leibniz-Science Campus GraFOx-II, funded by the Leibniz Association (W40/2019) and the Humboldt-Universität zu Berlin. T. Ku. and R. E.-H. acknowledge the support from the National Science Foundation through DMREF Grant No. DMR-1629477 for the film growth, and structural characterization.

# Experimental details

Epitaxial $CaVO_3$ films of 38 nm thickness were grown on 10×10 mm $LaAlO_3$ (100) substrates ($a$ = 3.792 Å) in a DCA M600 hybrid molecular beam epitaxy system. Growth details and the structural characterization are given in Ref. 23 and from reciprocal space maps by X-ray diffraction a tensile strain of 0.47 % was determined. Films investigated in this study stem from the optimal growth window (VTIP pressure of 77 mTorr). Electrical measurements were performed on a 5 mm × 5 mm sample in van-der-Pauw geometry and on a 2.5 mm × 5 mm piece in a longitudinally aligned four-probe geometry (in the following denoted as “four-probe geometry”). Ohmic contacts were provided by wire wedge-bonding with Al/Si (99%/1%) wires. A Keithley 6221/2182A Complete Delta Mode system combined with a Keithley 7001 switch matrix was used to measure *I-V* characteristics. Magnetic fields up to $\pm$7 T in the temperature range of 4 K to 55 K were applied in a Quantum Design Physical Property Measurement System under ambient conditions of helium atmosphere at standard pressure. A Model 7100 AC Transport Controller was used for transport measurements in the four-probe geometry[27].

*I-V* characteristics were determined by sweeping the current $I$ (in 100 points) from zero to its positive maximum, then to its negative maximum and back to zero and measuring the voltage $V$. The resistance was determined from the slope $R = \mathrm{d}V/\mathrm{d}I$, as is exemplarily depicted in Supplementary Fig. S1, and the uncertainty is below 0.1 %. In van-der-Pauw geometry, schematics see Fig. 1a, different measurement configurations were realized by swapping the current and voltage contacts. The averaged sheet resistance $R_s$ was obtained by solving the van-der-Pauw formula $\exp(-\frac{\pi R_{\text{horizontal}}}{R_s}) + \exp(-\frac{\pi R_{\text{vertical}}}{R_s}) = 1$. In the so-called four-probe geometry, schematics see Fig. 3a, the magnetoresistance data was determined by subtracting the antisymmetric part of the Hall resistance.

In both measurement geometries the angle-dependent measurements were performed by rotating the magnetic field from *perpendicular* (out-of-plane, $\theta = 0°$) to *in-plane* of the film (in-plane, $\theta = 90°$). In four-probe geometry two in-plane magnetic field configurations are investigated: For *transversal* MR the in-plane magnetic field is applied perpendicular to the current direction and for *longitudinal* MR, magnetic field and current are in parallel.

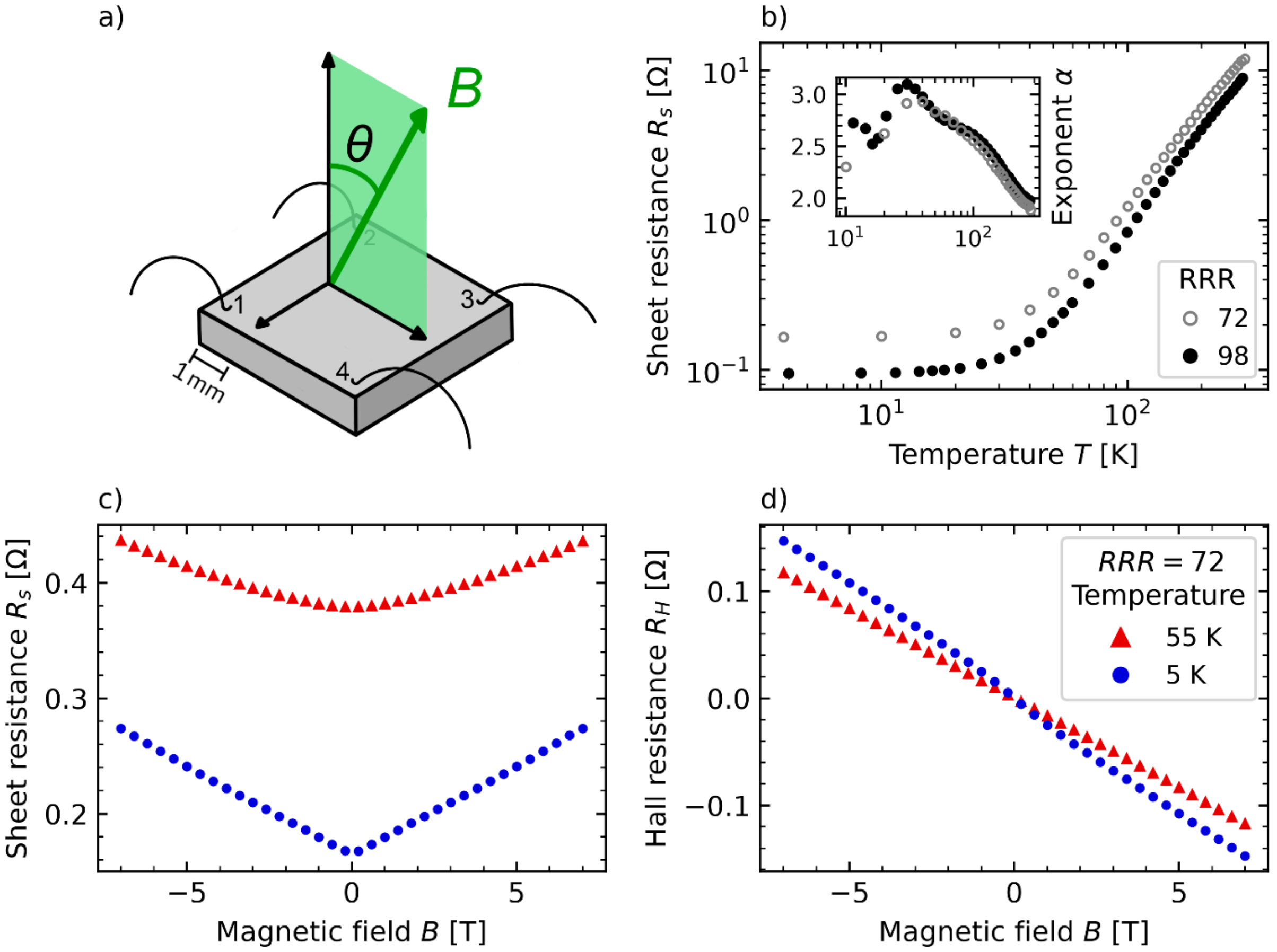

***Figure 1*** *a) Schematics of the contacts 1-4 in the van-der-Pauw geometry: shown in green are the magnetic field $B$ and its plane of rotation with the angle $\theta$. Voltages $V_{i,j}$ and currents $I_{m,n}$ are measured with all combinations ($i, j, m, n \in \{1,2,3,4\}$ and $i \neq j \neq m \neq n$) and the resistance averaged by the van-der-Pauw formula (see text). b) Temperature-dependent sheet resistance of two $CaVO_3$ thin films with RRR = 72 (open symbols) and RRR = 98 (filled symbols). Inset: exponent $\alpha$ of the sheet resistance $R_s = C \cdot T^{\alpha}$. And, $CaVO_3$ thin film (RRR = 72): c) magnetoresistances and d) Hall-resistances in perpendicular magnetic field B at temperatures of 5 K (blue circles) and 55 K (red triangles).*

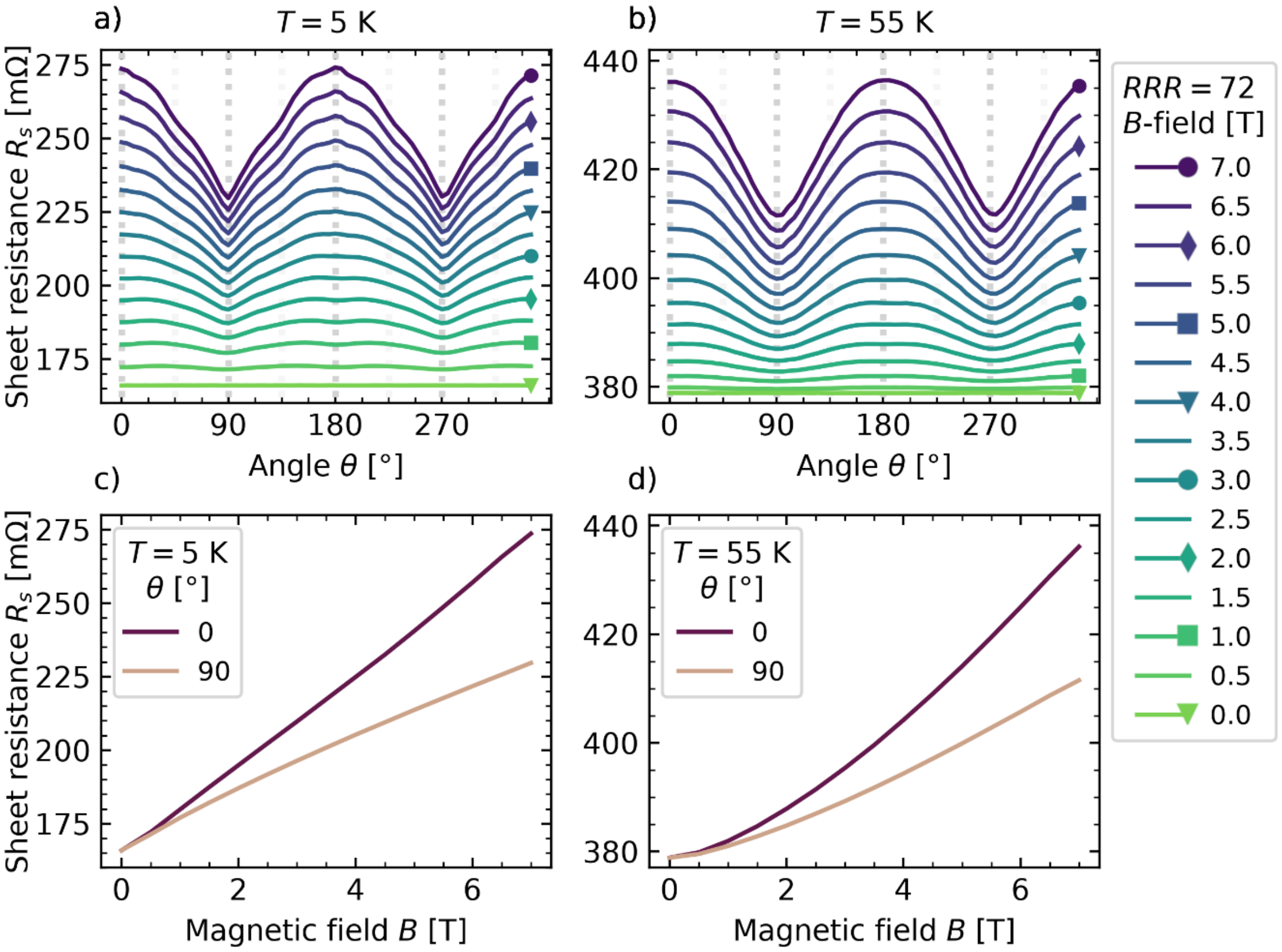

***Figure 2** $CaVO_3$ thin film (RRR = 72) in van-der-Pauw-geometry: Angular dependence of the magnetoresistance for a) T = 5 K and b) T = 55 K. And, perpendicular and in-plane magnetoresistance versus magnetic field at c) 5 K and d) 55 K.*

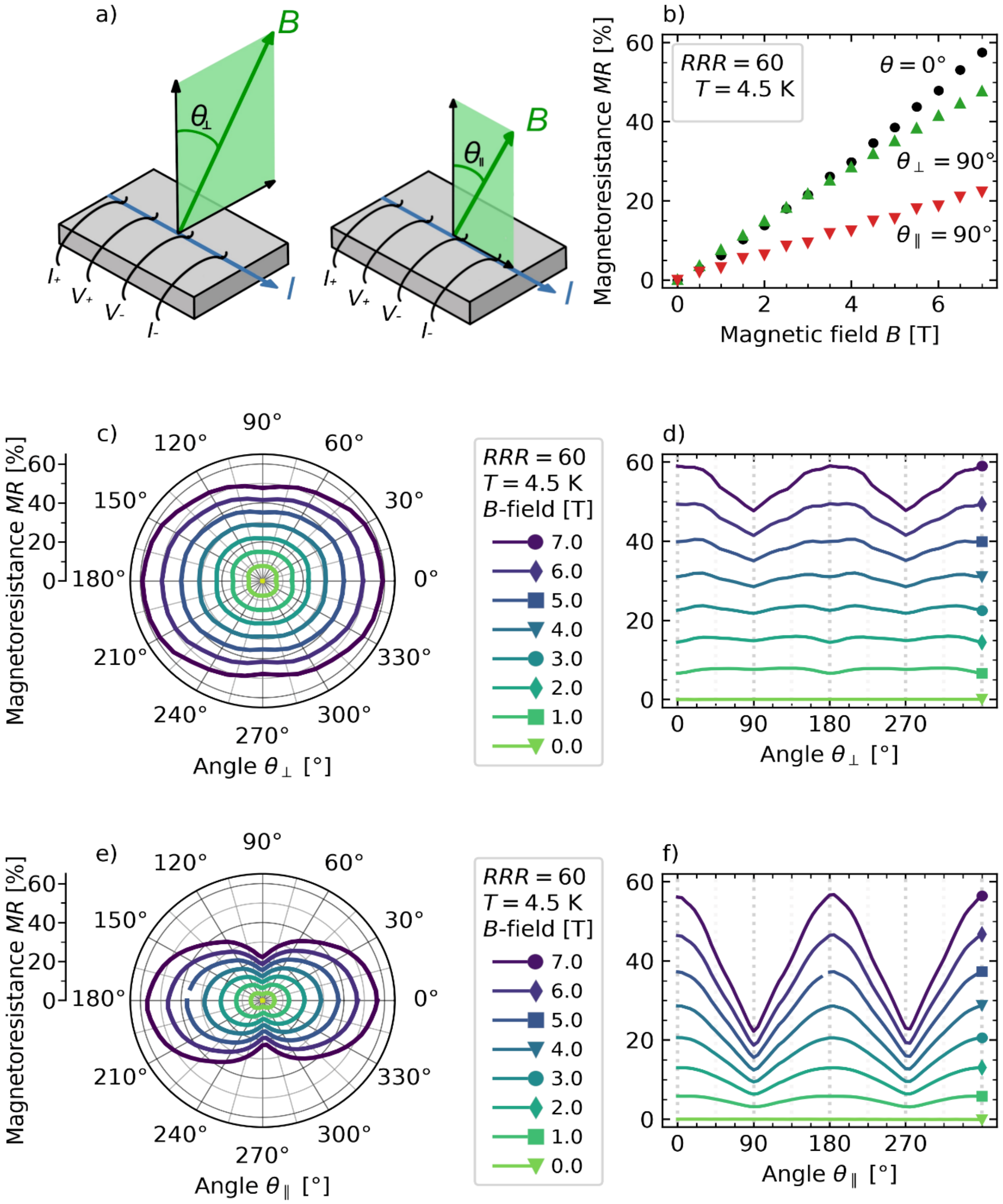

***Figure 3** Magnetoresistance of a $CaVO_3$ thin film (RRR = 60) in four-probe geometry: a) Schematic diagrams of transversal and longitudinal magnetoresistance. Drawn in green are the magnetic field B and its plane of rotation with the angle of rotation $\theta_{\perp}$ and $\theta_{\parallel}$, respectively. b) Field-dependent magnetoresistance for a perpendicular ($\theta = 0°$), transverse ($\theta_{\perp} = 90°$) and longitudinal ($\theta_{\parallel} = 90°$) magnetic field B at T = 4.5 K. c) and e) Polar plots of the angle-dependent magnetoresistance with rotation along $\theta_{\perp}$ and $\theta_{\parallel}$, respectively. d) and f) Angle-dependent magnetoresistance with rotation along $\theta_{\perp}$ and $\theta_{\parallel}$, respectively.*

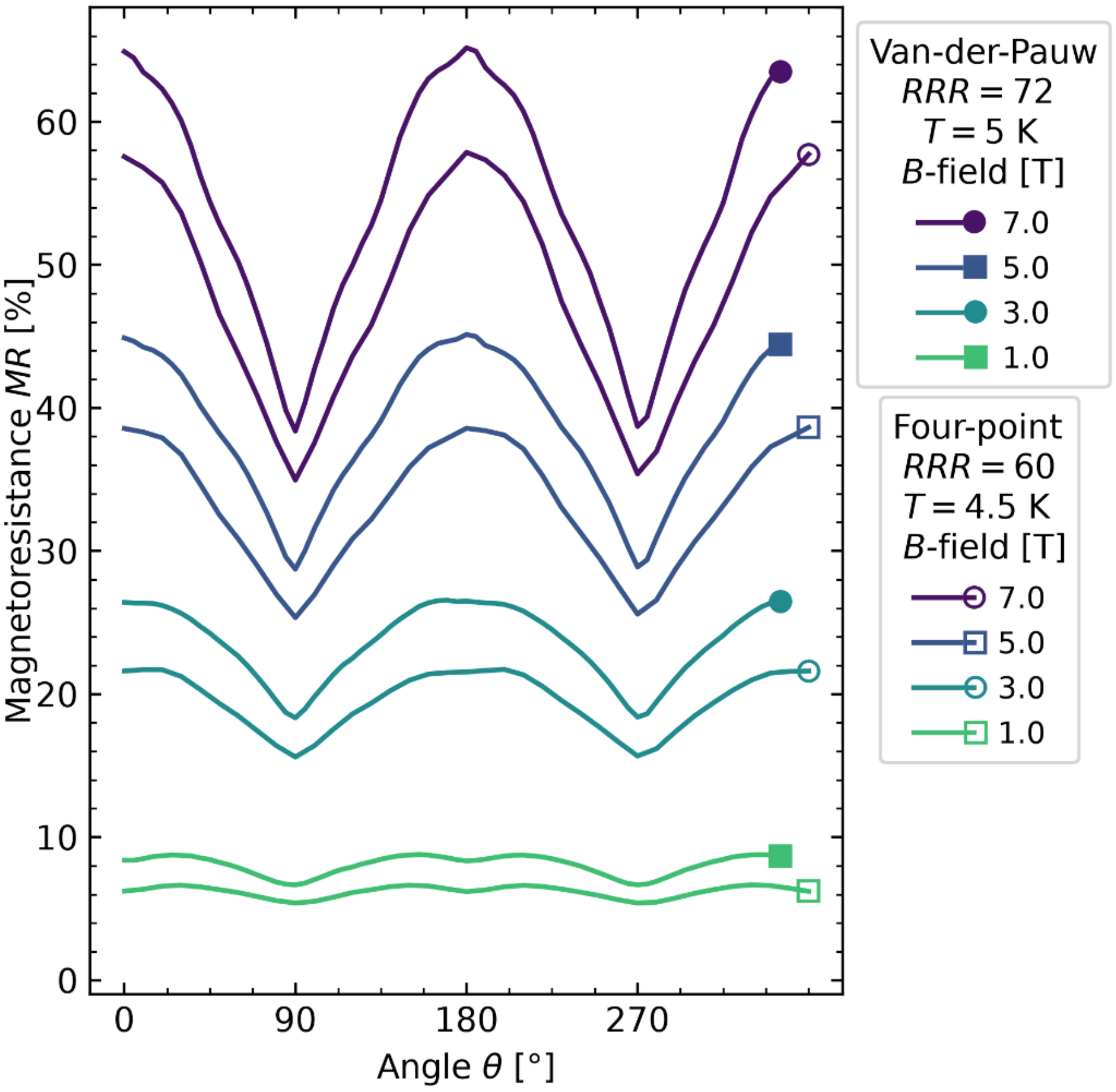

***Figure 4*** *Comparison of the angle-dependent magnetoresistance (MR) of two $CaVO_3$ thin films at four magnetic fields of 1 T, 3T, 5T and 7T: filled symbols denote the MR a film with RRR = 72 measured in van-der-Pauw geometry (average of both current directions) and open symbols denote the MR of a film with RRR = 60 measured in four-probe geometry.*

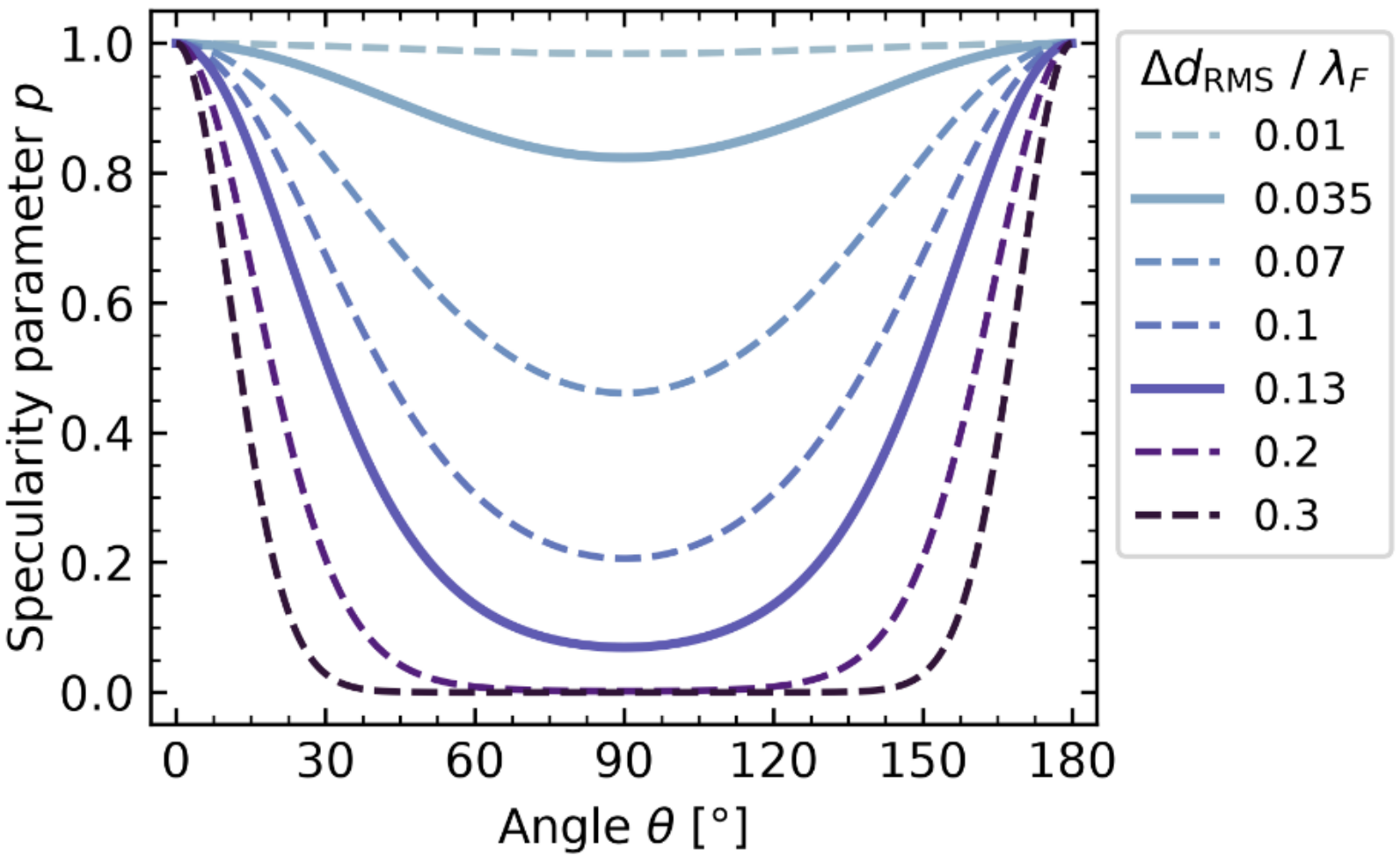

***Figure 5*** *Angle-dependent specularity parameter p for different ratios of root-mean-square roughness to Fermi-wavelength.*